# Decomposing time-varying rotavirus vaccine efficacy to quantify the impact of naturally acquired immunity: a re-analysis of the Rotasiil trial in Niger

Ziwei Zhao[1], Yin Bun Cheung[1,2,3]

1. Centre for Biomedical Data Science, Duke-NUS Medical School, National University of Singapore 20 College Road, Singapore 169856

2. Signature Programme in Health Services & Systems Research, Duke-NUS Medical School, 8 College Road, Singapore 169857

3. Tampere Center for Child, Adolescent and Maternal Health Research, Tampere University, Arvo Ylpön katu 34, Tampere 33520, Finland

ORCID:

Ziwei Zhao https://orcid.org/0009-0001-7027-4539

Yin Bun Cheung http://orcid.org/0000-0003-0517-7625

Correspondence:

Ziwei Zhao, Centre for Biomedical Data Science, Duke-NUS Medical School, National University of Singapore 20 College Road, Singapore 169856

zhaoziwei@u.duke.nus.edu

Tel: +65 97746293

# Abstract

Rotavirus vaccines are less efficacious and their efficacy appear to wane faster in low-income, high-burden settings than in high-income, low-burden settings. Earlier and more frequent infections among unvaccinated children may accelerate the acquisition of natural immunity, narrowing the contrast between trial arms and potentially mimicking waning vaccine-induced protection. We decomposed time-varying vaccine efficacy into a primary effect, representing vaccine-induced protection, and a secondary effect, representing the impact of reduced naturally acquired immunity. Using recurrent-episode data from the Rotasiil trial in Niger, we estimated the composite effect with the Andersen-Gill model and the primary effect with a conditional frailty model. The secondary effect was defined as the composite effect minus the primary effect. Each effect was estimated as a function of time and summarized using the area under the efficacy curve. Composite efficacy declined more steeply than primary efficacy. Averaged over 20 months of follow-up, composite and primary efficacy were 15.0% and 18.4%, respectively. The secondary effect remained negative throughout follow-up, increasing in magnitude from approximately −1 percentage point at 1 month to −5 percentage points at 20 months. These findings suggest that reduced naturally acquired immunity accounted for a small part of the apparent waning in this high-burden setting, whereas declining vaccine-induced protection was the dominant contributor. This framework and its estimation methods may extend to other vaccines against infections that confer partial immunity.

**Keywords:** rotavirus vaccine; vaccine efficacy; naturally acquired immunity; recurrent events; frailty model; waning efficacy

# Introduction

Rotavirus remains a leading cause of gastroenteritis and diarrheal death in young children [1]. Although oral rotavirus vaccines have substantially reduced this burden, their efficacy varies markedly across settings. Efficacy against rotavirus gastroenteritis has been found substantially higher and more sustained in high-income settings, such as Europe and United States [2–4], than in lower-income, high-burden settings like sub-Saharan Africa and developing-country settings in Asia [5–8]. In the Rotasiil vaccine trial in Niger, efficacy against severe rotavirus gastroenteritis was 60.3% in the first year of life but declined to 17.8% and was not statistically significant during the second year [9,10]. Efficacy against gastroenteritis of any severity likewise declined from 34.3% to a non-significant 3.0%. Trials of other oral rotavirus vaccines in high-burden Africa settings have shown similar declines [5,6,11]. The pattern extends beyond rotavirus vaccines. Efficacy of the RTS,S/AS01 malaria vaccine was lower at higher-burden sites and waned after the primary vaccination series [12,13]. Understanding why efficacy varies across settings is essential for informing vaccine deployment in populations with the greatest burden, interpreting vaccine mechanisms, and deciding whether and when to give booster doses.

Proposed explanations of the lower and waning vaccine efficacy in low-income, high-burden settings include maternal antibody, gut microbiota, co-infection, and malnutrition [14]. These mechanisms concern the biology of the vaccine or the host. A distinct epidemiologic mechanism is the natural immunity acquired through infection. Vaccine efficacy is typically estimated as a relative contrast in disease incidence or hazard between the vaccine and control arms from a randomized trial. In high-burden settings, unvaccinated children in the control arm are more likely to be infected early, and early infections confer partial protection against subsequent disease [15,16]. Children in the control arm therefore accumulate infection-induced natural immunity more rapidly. Because vaccination prevents some early episodes, it can reduce the impact of naturally acquired immunity in the vaccinated children. This narrows the contrast between trial arms and can make efficacy appear to wane even when vaccine-induced protection is stable. Evidence from the Rotasiil trial in Niger is consistent with this mechanism: 38% of placebo recipients had serological evidence of natural rotavirus exposure by approximately 18 weeks of age [10], indicating early acquisition of natural immunity in the control arm.

A child’s current disease risk may depend on the child’s past disease episode history, a phenomenon termed event dependence [17,18]. Naturally acquired immunity is one such form of event dependence: experiencing an episode lowers the risk of subsequent episodes. A conventional recurrent-event analysis using the Andersen-Gill model does not adjust for event dependence and therefore estimates the composite effect of the vaccine, which combines the primary effect, i.e., the protection of vaccine-induced immunity, with the secondary effect, i.e., the impact of reducing the acquired natural immunity [18,19]. The conditional frailty model isolates the primary effect. It conditions on event history by stratifying on the number of prior episodes and makes comparison only between intervention and control group children within the same stratum [17]. The first stratum contains person-time from randomization to first episode, the second stratum contains person-time from first to second episode, and so on. By blocking the pathway through episode history, it estimates protection of the vaccine-induced immunity alone. However, stratification generates a selection bias. Given the same (unobserved) background risk level, unvaccinated children are more likely than their vaccinated counterparts to enter the next stratum, unless the vaccine has no efficacy. Therefore, within the j-th stratum ($j>1$) defined by number of prior episodes since trial starts, the control group children have lower background risk level. To estimate the primary effect without selection bias, the conditional frailty model includes a term that represents unobserved heterogeneity, also known as frailty. The contrast between the composite and primary effects represents the secondary effect [19]. For rotavirus, where prior episodes confer partial protection against subsequent disease [15], vaccination may reduce recipients’ opportunities to acquire infection-induced natural immunity, so the composite effect is expected to be smaller than the primary effect. Many infectious disease vaccine studies estimate vaccine efficacy by Andersen-Gill model and report only the composite effect. A time to first event Cox model is also often applied to recurrent episodes by discarding all but the first episode. Restricting analysis to first events avoids event dependence. It provides an estimate of primary effect if and only if there is no unobserved heterogeneity. Otherwise, it generates a bias: high-frailty children may experience their first events earlier and leave the event-free risk set earlier. Selective depletion of high-frailty children biases the estimated efficacy over time towards the null value. Since “some frailty is always present” and ‘substantial frailty may therefore be more common than generally supposed’ [20,21], the Cox model’s estimand is hard to define and the finding is hard to interpret [22].

Time-varying vaccine efficacy is commonly estimated using a step function, which assumes that efficacy remains constant within each prespecified follow-up interval. Previous applications separating the composite, primary, and secondary effects of RTS,S malaria vaccine have similarly reported estimates for discrete follow-up intervals [19]. This approach can describe changes between intervals, but it does not capture changes within an interval and may obscure when the secondary effect emerges and how it develops over time. Estimating the effects as smooth functions of time can provide a continuous description in which their trajectories are read directly from the estimated curves. Recent work modeled recurrent-event intensity nonparametrically over calendar time and time since the most recent infection [23]. Their method flexibly characterized how prior infection modifies subsequent risk but did not partition the observed vaccine efficacy into primary and secondary effects with direct public-health interpretations.

Investigators of the Rotasiil trial proposed early natural infection and acquired immunity in the placebo arm as a possible explanation for the lower efficacy observed during the second year of life [10], but the contribution of this mechanism to the apparent waning of efficacy has not been quantified. We therefore estimated the composite and primary effects as continuous functions of time and derived the corresponding time-varying secondary effect. By expressing the secondary effect as the difference between continuous efficacy curves, we quantify both its evolution over follow-up and its contribution to the estimated number of episodes averted. We also summarized each effect using the area under its vaccine-efficacy curve (AUC) [24]. We applied this approach to all episodes of rotavirus gastroenteritis of any severity in the Rotasiil trial, used simulations to evaluate estimation accuracy, and compared the recurrent-event estimates with those obtained from a first-event Cox model. We hypothesized that the secondary effect would be negative and become increasingly negative over follow-up, reflecting reduced opportunities for vaccine recipients to acquire naturally induced protection and the progressive accumulation of natural immunity among placebo recipients.

# Methods

## *Rotasiil vaccine trial*

The Rotasiil vaccine trial was a double-blind, placebo-controlled, phase 3 trial conducted in Madarounfa, Niger, from 2014 to 2015 (NCT02145000). Its design and primary results have been reported [9,10]. Infants were randomized 1:1 to three oral doses of the bovine-human reassortant vaccine BRV-PV or matching placebo, given at approximately 6, 10, and 14 weeks of age. Follow-up in the per-protocol population began 28 days after the third dose. More than 93% of infants in each arm were followed for at least 19 months.

The trial’s primary endpoints counted only each child’s first episode of severe rotavirus gastroenteritis, and efficacy was estimated as an incidence-rate ratio. Estimation of primary and secondary effects requires recurrent episodes, but severe rotavirus gastroenteritis recurrences were too sparse to support it. Only 5 children experienced a second episode of severe rotavirus gastroenteritis, all in the placebo arm. We therefore analyzed all episodes of rotavirus gastroenteritis of any severity during the 20-month postvaccination follow-up, beginning 28 days after the third dose. An episode is defined as any gastroenteritis with a rotavirus-positive stool sample. Following an episode, an infant was not considered at risk for 5 days, and distinct episodes required at least 5 diarrhea-free days between them. The analysis included 3505 infants, 1778 in the vaccine arm and 1727 in the placebo arm.

## *Estimation of time-varying composite and primary effects*

We used the Andersen-Gill (AG) model to estimate the composite effect [25]. The hazard for the $i$th child was modelled as

$$\lambda_i(t) = \lambda_0(t) \exp[g_c(t)\, z_i],$$

where $\lambda_0(t)$ is an unspecified common baseline hazard, $z_i$ is intervention status (1 = vaccine, 0 = placebo), and $g_c(t) = \beta_{0c} + \beta_{1c} \log t$, where the subscript c stands for composite effect. Vaccine efficacy was defined as VE = 1 − HR, where HR is the hazard ratio for vaccine versus placebo: $HR(t) = \frac{\lambda(t|z_i = 1)}{\lambda(t|z_i = 0)} = \exp[g_c(t)]$, so the composite vaccine efficacy curve was

$$\widehat{VE}_c(t) = 1 - \exp[\hat{g}_c(t)] = 1 - \exp[\hat{\beta}_{0c} + \hat{\beta}_{1c} \log t]$$

Coefficients $\hat{\beta}_{0c}$ and $\hat{\beta}_{1c}$ were estimated with the `stcox` command in Stata (StataCorp, College Station, TX).

The primary effect was estimated with a conditional frailty (CF) model, which accounts for unobserved heterogeneity through a shared frailty term and for event dependence through stratification by event order [17,26]. The hazard of the $j$th episode at time $t$ for the $i$th child is

$$\lambda_{ij}(t) = \omega_i \, \lambda_{0j}(t) \exp\left[g_p(t) \, z_i\right],$$

where $\omega_i$ is a person-specific frailty assumed gamma-distributed with mean 1 and variance $\theta$, $\lambda_{0j}(t)$ is the baseline hazard for the $j$th episode, and $g_p(t) = \beta_{0p} + \beta_{1p} \log(t)$. The primary vaccine efficacy curve was

$$\widehat{VE}_p(t) = 1 - \exp\left[\hat{g}_p(t)\right] = 1 - \exp\left[\hat{\beta}_{0p} + \hat{\beta}_{1p} \log(t)\right],$$

where subscript p stands for primary effect. Since only a few children had more than 2 episodes, events with order $j \geq 2$ were pooled into a single stratum. Coefficients $\hat{\beta}_{0p}$, $\hat{\beta}_{1p}$, and the frailty variance $\hat{\theta}$ were estimated with the `strmcure` command in Stata [26].

In both models, we used $\log(t)$ as the time-varying term. Other candidate forms for $g(t)$ ($\sqrt{\mathrm{t}}$, $t$, and $1/t$ ) were compared by information criteria and they all fitted similarly. We used $AUC_c$ to summarize the time-varying composite $\widehat{VE}_c(t)$ over the interval of time from $t_1$ to $t_2$ [24]:

$$AUC_{c,\, t_1 - t_2} = \frac{\int_{t_1}^{t_2} \widehat{\mathrm{VE}}_c(t)dt}{\mathrm{t}_2 - \mathrm{t}_1},$$

where $t_1 = 0$ and $t_2 = 20$ were set as default and the subscript $t_1 - t_2$ will be omitted for the 20-month postvaccination follow-up. $AUC_p$ for time-varying primary $\widehat{VE}_p(t)$ can be computed analogously. This summary measure can average the time-varying VE(t) from $t_1$ to $t_2$ and is robust despite variations in trial design in terms of trial duration, timing of vaccination, seasonal transmission patterns, and sample attrition [24].

We also estimated the number of rotavirus gastroenteritis episodes averted (NCA) per 1000 children over the 20-month follow-up. We estimated the number of episodes averted by the composite effect, denoted $NCA_c$, using stepwise $AUC_{c,k}$ and incidence data from the control arm over the 20-month follow-up [24]:

$$NCA_c = 1000 \sum_{k=1}^{20} AUC_{c,k} \left( \frac{E_{0k}}{T_{0k}} \Delta time \right)$$

where $AUC_{c,k}$ averaged $VE_c(t)$ within the $k$-th month ($k$=1, 2, …, 20) since completion of vaccination, $E_{0k}$ and $T_{0k}$ are respectively the number of events and person-time in the control group during the $k$-th month, and Δtime is the duration of the interval and is one month here. The number of episodes averted by the primary effect, denoted $NCA_p$, were estimated analogously using $AUC_{p,k}$.

We additionally estimated the time-varying efficacy from time to the first episode using the Cox model with time-varying effect for comparison. As noted earlier, its estimand corresponds to the primary effect only if there is no frailty.

### *Estimation of the secondary effect*

We defined the time-varying secondary effect on the additive vaccine-efficacy scale as $\widehat{VE}_s(t) = \widehat{VE}_c(t) - \widehat{VE}_p(t)$, where subscript s stands for secondary effect. Previous studies expressed the secondary effect multiplicatively through the ratio of the composite and primary hazard ratios [19]. We instead used the difference in vaccine efficacy because it corresponds directly to the vertical separation between the two efficacy curves and can therefore be read directly from the graphical presentation. It also provides an exact additive decomposition on the AUC scale: $AUC_s = AUC_c - AUC_p$. Confidence intervals of $\widehat{VE}_s(t)$ and $AUC_s$ were obtained from 1,000 child-level bootstrap replicates, with frailty variance fixed at its full-data estimate; sensitivity analyses used alternative fixed values. Details of the bootstrapping procedure are included in Supplementary Material 1. The number of episodes averted by the secondary effect can be computed as $NCA_s = NCA_c - NCA_p$.

### *Simulation study*

We performed simulations to assess how the conditional frailty model behaves when recurrences are sparse and to understand how the magnitude of frailty affects the interpretation of the estimand from a first-event analysis. We simulated recurrent-event trial data that mimicked the rotavirus vaccine case study in sample size, follow-up duration and data pattern, with a known time-varying primary effect, magnitude of event dependence, and gamma-distributed frailty, using a thinning algorithm. True values were $\beta_{0p} = -0.57$, $\beta_{1p}$ = 0.17, and a primary $AUC_p$ of 0.196 over 20 months. We generated 100 replicates each at frailty variance $\theta = 1$ and $\theta = 0.2$. Each replicate was analyzed by the Cox model for first-events and AG and CF models for recurrent events. Full design of the simulations is included in the Supplementary Material 2.

# Results

## *Composite and primary efficacy over time*

Among 3505 infants, 539 experienced at least one episode of rotavirus gastroenteritis during 20 months of follow-up, contributing 575 episodes in total (Table 1). Specifically, 233 vaccine and 306 placebo recipients had at least one episode, and the trial arms contributed 248 and 327 episodes respectively. Most infected children had a single episode. Only 34 children had more than one episode, so recurrences were sparse.

[Table 1 about here]

The estimated composite effect declined more steeply than the primary effect (Figure 1, Table 2). They both began near 43% at 1 month. By 12 months, the composite effect had fallen to 8% while primary effect remained at 12%, and by 20 months the composite effect reached zero while the primary effect remained positive. Over 20 months, the summary efficacy measure for composite effect ($AUC_c$) was 15.0%, and for primary effect ($AUC_p$) it was 18.4%. For secondary effect $AUC_s$, the summary efficacy measure was $AUC_c - AUC_p = -0.034$, and visually it is the area of the gap between the composite and primary VE curves shown in Figure 1. The first-event estimate ($AUC$ = 18.9%) was close to the primary effect estimate.

[Table 2 about here]

[Figure 1 about here]

## *Secondary effect*

The estimated secondary effect over 20-month follow-up and its pointwise 95% confidence band are shown in Figure 2. The effect was negative throughout, growing in magnitude from about −1.4% at 1 month to about −4.6% at 20 months (Table 2, Figure 2). The band excluded zero from about 0.6 months onward throughout the whole follow-up. At 20 months the pointwise interval was −8.7% to −1.7%. Summarized on the AUC scale, the secondary effect was −3.4 percentage points (95% CI: −5.7 to −1.5), again excluding zero. The negative sign means the composite effect is smaller than the primary effect. This is consistent with the hypothesis that the vaccine has an impact of reducing vaccine recipients’ opportunities to acquire natural immunity, narrowing the apparent contrast between arms when estimating the composite effect. Its increasingly negative trend over follow-up reflects the progressive accumulation of naturally acquired immunity among placebo recipients.

The composite effect was estimated to avert 51.0 episodes per 1,000 children per 20 months, compared with 55.7 episodes for the primary effect. Their difference corresponded to a secondary effect of −4.7 episodes per 1,000 children per 20 months. Thus, the vaccine impact on reducing the naturally acquired immunity offset an estimated 4.7 episodes per 1,000 children that would otherwise have been averted through vaccine-induced protection during the 20-month trial duration.

[Figure 2 about here]

## *Simulation: Frailty variance and the relationship among the three model estimands*

In the simulation with low frailty variance ($\theta=0.2$), the first-event and primary effect estimates were close to each other, whereas the composite-effect estimate was separated from them (Table 3). This mimicked the pattern observed in the Rotasiil vaccine trial. When the frailty variance $\theta$ is 1, selective depletion of high-frailty children biases the first-event estimate toward the null, making it close to the composite effect estimate (Table 3). Taken together, these patterns suggest that frailty was small in the Rotasiil vaccine trial, and the first-event estimand approximated the primary effect in this dataset.

Frailty variance is not directly observable, but it generates over-dispersion in number of episodes across children. This over-dispersion is directly observable in the Rotasiil trial because there was little variation in follow-up duration per child. Otherwise the observation may be obscured by variability in follow-up duration. When frailty variance is large, some children are much more susceptible than others, and a higher proportion of children may experience a second or more episodes. In the Rotasiil vaccine trial, recurrent rotavirus gastroenteritis was uncommon: among 539 children who experienced at least one episode, only 34 (6.3%) experienced two or more episodes (Table 1). This proportion of recurrence among children with at least one episode lay between the corresponding simulation averages of 5.1% when ($\theta=0.2$) and 8.1% when ($\theta=1$), and was slightly closer to the former. Thus, the observed recurrence pattern resembled the lower-frailty simulation setting.

[Table 3 about here]

The fitted frailty variance of $\hat{\theta}$=0.82 (95% CI: 0.75 to 0.90) from the Rotasiil vaccine trial data may have been overestimated. The simulation study showed upward bias in the CF estimate of $\hat{\theta}$: the mean estimate was 1.34 when the true $\theta$=1 and 0.55 when the true $\theta$=0.2. In contrast, the CF estimates of the regression coefficients and primary-effect AUC remained close to their true values. This pattern is consistent with the known difficulty of estimating frailty variance when recurrent episodes are sparse. With few episodes per child, frailty and a time-varying effect can be difficult to distinguish, potentially inflating the estimated frailty variance [27]. Therefore, when the CF model is applied to sparse recurrent-event data, such as the Rotasiil vaccine trial data, its estimate of frailty variance should be interpreted cautiously, whereas the regression-coefficient and AUC estimates remain mostly unbiased.

## Discussion

Using data from all episodes in the Rotasiil vaccine trial in Niger, we decomposed the time-varying composite effect of the Rotasiil vaccine into primary and secondary effects. The composite effect declined more steeply than the primary effect, and the secondary effect was negative and became increasingly negative over the 20-month postvaccination follow-up. Nevertheless, the magnitude of separation between the composite and primary curves was modest relative to their overall decline. Thus, the vaccine impact of reducing naturally acquired immunity accounted only for a small part of the apparent waning. The estimates suggest that declining vaccine-induced protection contributed more to the apparent waning than the vaccine-associated reduction in naturally acquired immunity. Consistent with this interpretation, the NCA estimate suggested that the impact of naturally acquired immunity only offset an estimated 4.7 episodes per 1,000 children that would otherwise have been averted through vaccine-induced protection.

A negative secondary effect was also reported in an analysis of the PROVIDE rotavirus vaccine trial in Dhaka, Bangladesh [28]. The PROVIDE analysis estimated the primary effect by restricting the analysis to episode-naive risk periods and excluding risk periods after prior exposure in both trial arms. Our approach differs from the PROVIDE analysis in two important aspects. First, restricting the analysis to episode-naive risk periods is essentially equivalent to a time-to-first-event analysis because each child contributes risk time only until their first documented episode. If underlying susceptibility varies among children, more susceptible children tend to experience episodes sooner and are selectively removed from the risk set. In contrast, the conditional frailty model we used retains all risk periods and accounts for this heterogeneity through the shared frailty term, so the estimated primary effect is not confounded by this source of selection. Second, PROVIDE analysis estimated average effects over the entire postvaccination period and separately within the first and second years. These estimates describe the average magnitude of the secondary effect within each yearly interval but not its trajectory over time. By estimating the composite, primary, and secondary effects as smooth functions of time, our approach showed that the secondary effect strengthened progressively over time.

An analysis restricted to first episodes provides an estimand that needs to be interpreted carefully. At the 2008 WHO MALVAC consultation, statisticians favored time-to-event analysis over the proportion remaining event-free at a fixed time for evaluating incident infection and clinical malaria in vaccine trials. To assess public-health impact, however, the consultation recommended reporting all episodes experienced by each participant, rather than only the first, along with the duration of efficacy. It also called for further methodological research on multiple-episode data [29]. A Cox model restricted to first events cannot quantify the overall effect of vaccination on recurrent disease and does not estimate the primary effect unless frailty is minimal or absent. Once children experience their first episode and leave the risk set, selective depletion of more susceptible children can change the composition of the vaccine and placebo groups, causing the time-varying efficacy to attenuate toward the null even without corresponding loss of vaccine-induced immunity. In this Rotasiil vaccine trial data, however, the first-event efficacy curve closely followed the primary-effect curve, with AUC estimates of 18.9% and 18.4%, respectively. The simulations reproduced this agreement when frailty variance was relatively low, whereas greater heterogeneity shifted the first-event estimate toward the null. Thus, first-event analysis provided a useful conventional comparator in this trial, but its close agreement with the primary effect appears to be specific to settings with relatively low frailty variance and should not be interpreted as a general substitute for primary effect.

In the Rotasiil vaccine trial, the secondary effect was statistically distinguishable from zero but small in magnitude. Averaged over the 20-month follow-up, it reduced measured efficacy by 3.4 percentage points, against a primary effect of 18.4%. Thus, the reduced naturally acquired immunity accounted for only a small part of the observed decline of composite effect in this trial; most of the observed decline reflects waning of the vaccine-induced protection itself. Nevertheless, this decomposition changes how the overall efficacy estimate should be interpreted. A booster dose aims to restore vaccine-induced immunity, not to remove the secondary effect that arises from the infections the vaccine has previously prevented. The primary effect is therefore more relevant to the determination of the timing of a booster. In this trial, composite efficacy fell below any given level earlier than primary efficacy did; a booster scheduled based on the composite effect would therefore be given before vaccine-induced protection had waned to that level.

The sign of the secondary effect depends on how an earlier episode affects subsequent risk. For rotavirus, prior infection generally reduces the risk or severity of later disease, so preventing an early episode also reduces the opportunity to acquire natural protection. This produces a negative secondary effect that partly offsets the primary effect. In high-burden settings, a lower composite effect may partly reflect faster acquisition of natural immunity in the control arm rather than weaker vaccine performance. A positive secondary effect could occur if prior infection increased susceptibility to subsequent disease among controls or if vaccinated children derived additional benefit from prior exposure. For example, it has been suggested that an earlier episode of acute otitis media may increase the risk of developing subsequent episodes [30]. Pneumococcal conjugate vaccination, which can prevent acute otitis media [31], may therefore be suspected to have a positive secondary effect. If that is true, the composite effect would be larger than the primary effect. The sign and time course of the secondary effect thus convey information about the disease history dynamics of the study population.

The conceptual framework and analytic methods can be applied to other vaccines with time-varying efficacy against infections for which recurrent outcome events are observable. The RTS,S/AS01 malaria vaccine [12] is an example. Multiple malaria episodes per child are common in malaria vaccine trials, and RTS,S/AS01 efficacy wanes and appears to be lower at higher-transmission sites. Repeated respiratory infections, including COVID-19, represent another setting in which the evolving immunity of the comparison arm may shape apparent efficacy over time [32].

This analysis of the Rotasiil vaccine trial has several limitations. Recorded episodes of rotavirus gastroenteritis are a conservative proxy for prior exposure because subclinical infection can also confer immunity. Naturally acquired immunity in the control arm may therefore have been greater than the recorded episodes indicate, and the true secondary effect may have been larger than estimated. In addition, analysis results from this single trial do not provide conclusive evidence of the impact of natural immunity. Applying the framework and methods across trials and settings would improve understanding of how the secondary effect varies with disease burden and transmission intensity. The conceptual framework itself also carries some limitations. Distinguishing a time-varying effect from unobserved heterogeneity using a frailty model is difficult when clustered survival data are sparse, and the two can be hard to tell apart [27]. Our simulations showed that the frailty variance estimated by the conditional frailty model was inflated, even though the regression coefficients on which the primary effect depends remained accurate. The bootstrap confidence intervals did not fully account for uncertainty in frailty variance, although sensitivity analyses using its estimated lower and upper confidence limits produced similar results. Finally, the decomposition requires recurrent episodes in both trial arms and therefore cannot be applied to rare endpoints.

**Acknowledgments**

We thank Epicentre for sharing data from the Rotasiil efficacy trial in Niger under a data sharing agreement with the National University of Singapore (Duke-NUS Medical School).

## Data availability

The rotavirus vaccine trial data is owned by Epicentre, which had no role in the present manuscript. The authors obtained access to the data via application to and permission by Epicentre. The authors have no right to share the data. Request for access to the data may be submitted to the data owner for their consideration.

## Code availability

Stata and R codes reproducing simulation and re-analysis results can be obtained from https://github.com/ZiweiZhao99/Rotasiil_VE_decomposition.

## Funding

This work was supported by the Duke-NUS Signature Research Programme funded by the Ministry of Health, Singapore.

## Ethics approval

Analysis of the de-identified data was approved by National University of Singapore Institutional Review Board (ref: NUS-IRB-2022-510).

## Declaration of Interest

The authors declare that they have no known competing financial interests or personal relationships that could have appeared to influence the work reported in this paper.

# CRediT authorship contribution statement

**Ziwei Zhao**: Writing: Writing - original draft, Writing - review & editing, Conceptualization, Data curation, Formal analysis. **Yin Bun Cheung**: Conceptualization, Methodology, Writing - review & editing, Supervision.

# Declaration of generative AI and AI-assisted technologies in the manuscript preparation process

The authors drafted the manuscript and then used ChatGPT and Claude to improve fluency of writing. After using these tools, the authors reviewed and edited the content as needed and take full responsibility for the content of the published article.

| **Number of episodes** | **Vaccine**<br>**(N=1778)** | **Placebo**<br>**(N=1727)** | **Total**<br>**(N=3505)** |
| --- | --- | --- | --- |
| 0 | 1545 | 1421 | 2966 |
| 1 | 218 | 287 | 505 |
| 2 | 15 | 17 | 32 |
| 3 | 0 | 2 | 2 |
| ≥1 | 233 | 306 | 539 |
| ≥2 | 15 | 19 | 34 |
| **Total episodes:** | **248** | **327** | **575** |

**Table 1**. Number of children by count of rotavirus gastroenteritis episodes of any severity during 20 months of follow-up, by treatment arm and overall.

| **Model** | $\hat{\boldsymbol{\beta}}_0$ | $\hat{\boldsymbol{\beta}}_1$ | $\hat{\boldsymbol{\theta}}$ | **AUC** | **VE 1 mo** | **VE 6 mo** | **VE 12 mo** | **VE 20 mo** |
| --- | --- | --- | --- | --- | --- | --- | --- | --- |
| First event (Cox) | −0.532 | 0.156 | − | 0.189 | 0.41 | 0.22 | 0.13 | 0.06 |
| Composite (AG) | −0.549 | 0.186 | − | 0.150 | 0.42 | 0.19 | 0.08 | -0.01 |
| Primary (CF) | −0.572 | 0.178 | 0.82 | 0.184 | 0.44 | 0.22 | 0.12 | 0.04 |
| Secondary (AG − CF) | − | − | − | −0.034 | −0.014 | −0.030 | −0.038 | −0.046 |

**Table 2.** First-event (by Cox model), composite (by Andersen-Gill model), and primary (by conditional frailty model) effect estimates of time-varying efficacy against rotavirus gastroenteritis, Rotasiil vaccine trial.

| **True $\boldsymbol{\theta}$** | **Model** | **$\hat{\boldsymbol{\beta}}_0$ (bias)** | **$\hat{\boldsymbol{\beta}}_1$ (bias)** | **AUC** | **$\hat{\boldsymbol{\theta}}$ (bias)** |
| --- | --- | --- | --- | --- | --- |
| 1 | First event (Cox) | −0.538 | 0.175 | 0.153 | |
| 1 | Composite (AG) | −0.540 | 0.173 | 0.159 | |
| 1 | Primary (CF) | −0.566 (−0.7%) | 0.160 (−5.8%) | 0.202 (+3.1%) | 1.34 (+34%) |
| 0.2 | First event (Cox) | −0.568 | 0.168 | 0.191 | |
| 0.2 | Composite (AG) | −0.558 | 0.176 | 0.170 | |
| 0.2 | Primary (CF) | −0.573 (+0.5%) | 0.167 (−1.8%) | 0.197 (+0.5%) | 0.55 (+175%) |

**Table 3:** Simulation results by Stata strmcure command: mean estimate (and relative bias for CF model) over 100 replicates, by model and true frailty variance. True $\beta_0 = -0.570$, $\beta_1 = 0.170$, primary-effect $\mathrm{AUC_p} = 0.196$.

# Figures

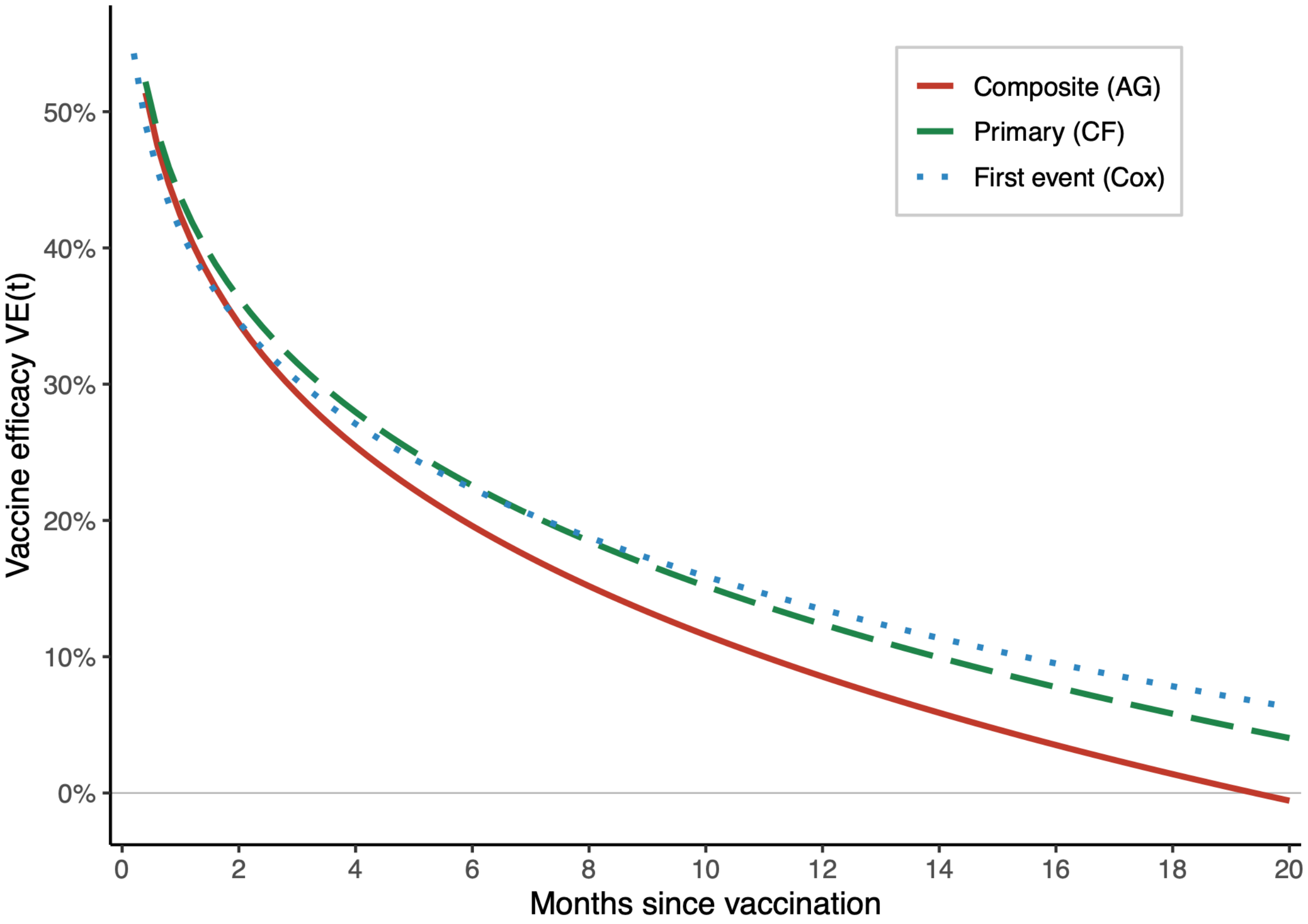

**Figure 1.** Estimated efficacy against rotavirus gastroenteritis over 20 months in the Rotasiil vaccine trial, from three models: first event (Cox model, time to first episode), composite (Andersen-Gill, all episodes), and primary (conditional frailty, all episodes).

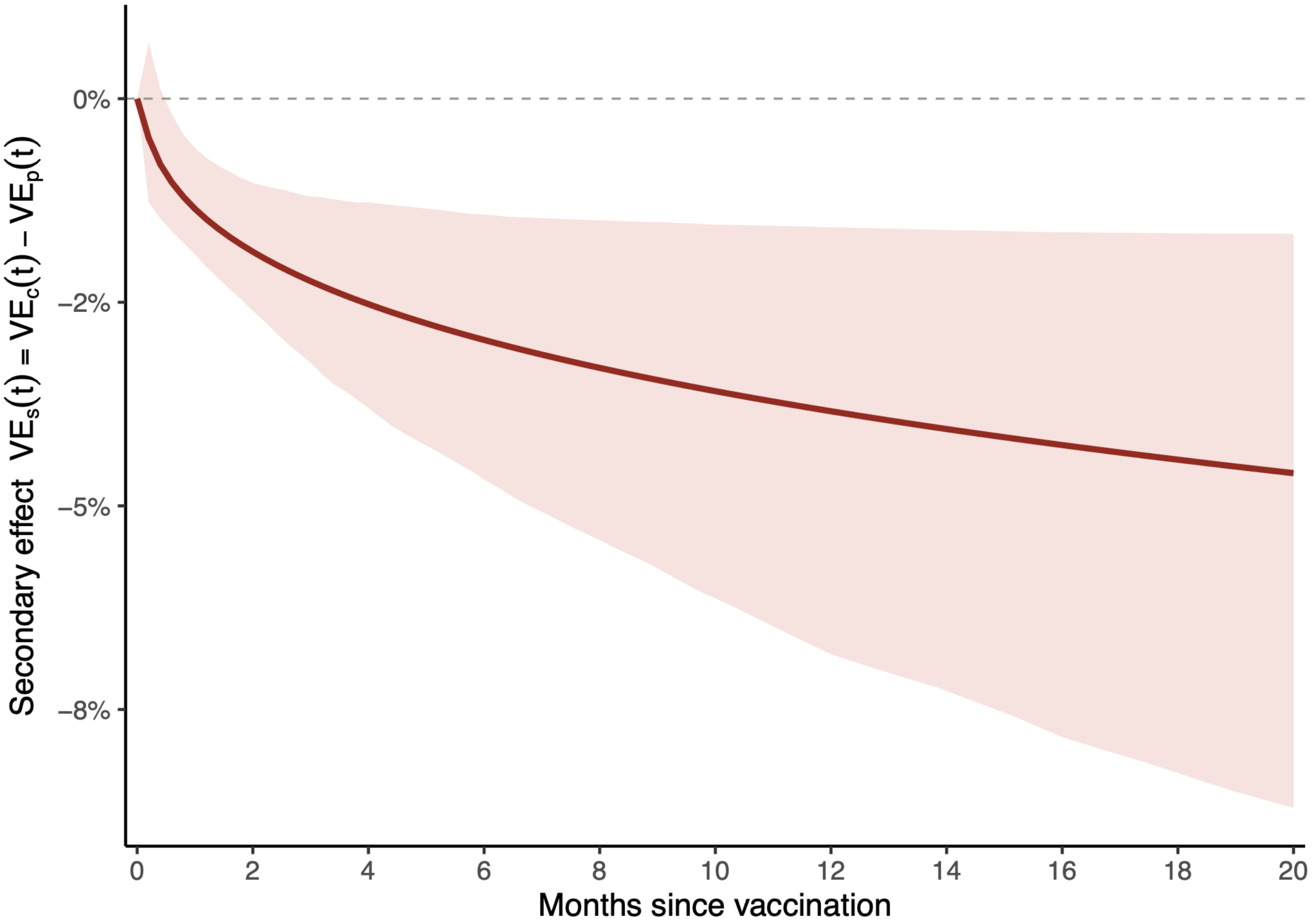

**Figure 2.** Estimated secondary effect over 20 months, defined as the difference between the composite and primary efficacy curves: $\widehat{VE}_s(t) = \widehat{VE}_c(t) - \widehat{VE}_p(t)$, with a pointwise bootstrap 95% confidence band.

# Supplementary Material 1

## ***Bootstrap and sensitivity analysis***

Confidence intervals for the secondary effect were obtained by a nonparametric bootstrap that resampled children with replacement. We used 1000 replicates and report percentile intervals. The point estimates, including the frailty variance $\hat{\theta}$, were obtained from the conditional frailty model fitted to the full data by `strmcure` command in Stata. Refitting that model in every replicate was computationally prohibitive on the finely split data required for exact-time evaluation, so the bootstrap was carried out in R. In each replicate, $\theta$ was held fixed at its full-data `strmcure` estimate ($\hat{\theta} = 0.824$), and the Andersen-Gill and conditional frailty regression coefficients were refitted with R’s `coxph` function. The resulting interval reflects the sampling variability of the coefficients conditional on $\theta$. We did not let `coxph` estimate $\theta$, because its estimates were unreliable (Supplementary Material 2); in simulations, this two-step strategy ($\theta$ from `strmcure`, coefficients from `coxph` with $\theta$ fixed) recovered the primary-effect AUC with little bias (Table S2).

We repeated the bootstrap with $\theta$ set to the lower and upper limits of its full-data 95% confidence interval, 0.751 and 0.897 (Table S1). The point estimate of the secondary effect ranged from −0.031 to −0.036 across these values, and the interval bounds moved by at most 0.004 (relatively 9.5%), against a main interval width of 0.042. All three intervals excluded zero. Conditioning on $\theta$ therefore has little effect on the resulting confidence interval of the secondary effect in this data.

| **$\theta$** | **Secondary effect (AUC)** | **95% CI** |
| --- | --- | --- |
| 0.751 (lower limit) | −0.031 | −0.054 to −0.013 |
| 0.824 (estimate) | −0.034 | −0.057 to −0.015 |
| 0.897 (upper limit) | −0.036 | −0.061 to −0.016 |

**Table S1.** Secondary effect on the area-under-the-curve (AUC) scale, with the frailty variance $\theta$ fixed at its full-data estimate and at the limits of its 95% confidence interval. Each row is a separate bootstrap of 1000 replicates.

# Supplementary Material 2

## *Simulation Design*

We simulated recurrent-event data that approximate the setting of the trial of Rotasiil in Niger in terms of sample size (about 1700 subjects per trial arm) and follow-up duration (about 20 months), with a time-varying primary effect, event dependence, and gamma-distributed frailty, using a thinning algorithm. The true coefficients were $\beta_0 = -0.57$ and $\beta_1 = 0.17$, giving a primary-effect area under the curve of 0.196 over 20 months. We generated 100 replicates each at $\theta = 1$ and $\theta = 0.2$.

Each replicate was analyzed exactly as the trial data. The first-event, Andersen-Gill, and conditional frailty models were fitted with the time-varying effect, using Breslow’s method for ties. In the conditional frailty model the highest event orders were pooled so that the pooled stratum contained at least 5% of failures.

## *Algorithm for recurrent event times simulation*

For the $i$th subject, the $j$th recurrent event time was generated from the hazard

$$\lambda_{ij}(t) = \lambda_0(t) \cdot j^{-1} \cdot \omega_i \cdot \exp[(\beta_0 + \beta_1 \log(t))z_i]$$

where $\lambda_0(t) = 0.037 \cdot \exp(-0.18t)$ is the baseline hazard, $j^{-1}$ is the event-dependence multiplier after $j - 1$ previous events, $\omega_i$ is the subject’s frailty, and $z_i$ is the intervention indicator. Let $\tau = 20$ be the follow-up time in month, $n = 3400$ be the total number of subjects. Event times were generated by thinning algorithm (Lewis and Shedler, 1979):

1. For each subject $i$, draw $\omega_i$ from a gamma distribution with shape $1/\theta$ and scale $\theta$, so that $E(\omega_i) = 1$ and $Var(\omega_i) = \theta$. Assign $z_i = 1$ for the first $n/2$ subjects and $z_i = 0$ otherwise.

2. Set the dominating rate $\bar{\lambda} = 1.5 \cdot 0.037 \cdot \max(\omega_i)$, which satisfies $\lambda_{ij}(t) \leq \bar{\lambda}$ for all $t$ and all $i$.

3. Set $T^* = 0$ and $j = 1$.

4. Draw $R \sim Exp(\bar{\lambda})$ and update $T^* = T^* + R$. If $T^* \geq \tau$, stop: the subject contributes a censored interval ending at $\tau$ with censoring status $\delta = 0$.

5. Otherwise draw $V \sim U(0,1)$ and evaluate

$$\lambda(T^*) = 0.037 \cdot \exp(-0.18\, T^*) \cdot j^{-1} \cdot \omega_i \cdot \exp[(\beta_0 + \beta_1 \log(T^*))\, z_i]$$

6. If $V \leq \frac{\lambda(T^*)}{\bar{\lambda}}$, accept the point: record an event at $T^*$, set $j = j + 1$, censoring status $\delta = 1$, and return to step 4. Otherwise reject it and return to step 4 without updating $j$.

### ***R and Stata comparison on the conditional frailty model***

The conditional frailty model can be fitted using either `strmcure` command in Stata or in R’s `coxph` function. The two implementations estimate the frailty variance by different algorithms. To compare them, we fitted both to the same 100 simulated datasets at each frailty variance, so that any difference reflects the software alone.

Both R and Stata implementations converged on all 100 datasets, but they behaved very differently, in addition to the R implementation being faster. The R implementation’s estimate of the frailty variance collapsed to essentially zero in most replicates (55% of datasets at $\theta = 1$ and 88% at $\theta = 0.2$ gave $\hat{\theta} < 0.0001$), so in those replicates the conditional frailty model reduced to a stratified Cox model without a frailty term. Among the remaining replicates the estimates were highly dispersed, ranging up to $\hat{\theta} = 13$. The Stata implementation produced non-degenerate estimates throughout, although they were upward-bias (mean $\hat{\theta} = 1.34$ at $\theta = 1$ and mean $\hat{\theta} = 0.55$ at $\theta = 0.2$). The Stata estimator was nearly unbiased for the primary-effect area under the curve, with bias +3.2% at $\theta = 1$ and +0.5% at $\theta = 0.2$. The R implementation underestimated it, with bias −12.5% and −11.3% respectively (Table S2). We also refitted each simulated dataset with `coxph` while holding $\theta$ fixed at that replicate’s `strmcure` estimate, which repeats exactly what we did in the bootstrap (Supplementary Material 1). This approach closely reproduced the `strmcure` results (Table S2, mean AUC 0.196 and 0.191; relative bias +0.3% and −2.2%), so `coxph` gives nearly unbiased coefficients when it is given the `strmcure` estimate of $\theta$. The primary effect is central to the conceptual framework and `strmcure` in Stata estimated the primary-effect AUC with little bias, whereas R’s `coxph` underestimated it, we therefore used `strmcure` for the point estimates of the primary effect.

| **Method** | **True $\theta$=1** | | **True $\theta$=0.2** | |
| --- | --- | --- | --- | --- |
| | **AUC (bias)** | **Estimated $\theta$** | **AUC (bias)** | **Estimated $\theta$** |
| Stata strmcure,<br>$\theta$ estimated | 0.202 (+3.2%) | 1.34 | 0.197 (+0.5%) | 0.55 |
| R coxph,<br>$\theta$ estimated | 0.171 (−12.5%) | 0.89 | 0.173 (−11.3%) | 0.14 |
| R coxph, $\theta$ fixed at the replicate’s strmcure estimate | 0.196 (+0.3%) | - | 0.191 (−2.2%) | - |

**Table S2.** Mean primary-effect area under the curve (AUC, with relative bias) and mean estimated frailty variance $\theta$ over the same 100 simulated datasets at each true $\theta$. The conditional frailty model was fitted by Stata strmcure, by R coxph, and by R coxph with $\theta$ fixed at that replicate’s strmcure estimate; the last is the strategy used for the bootstrap (Supplementary Material 1). True AUC = 0.196. -, $\theta$ not estimated.